\documentclass[aps,prd,twocolumn,superscriptaddress,nofootinbib,longbibliography]{revtex4-2}

\usepackage[]{mathtools}
\usepackage{bm}
\usepackage{graphicx}
\usepackage{subfigure} 
\usepackage[colorlinks,linkcolor=blue,anchorcolor=blue,citecolor=blue]{hyperref} 
\usepackage{verbatim}
\usepackage{booktabs}
\usepackage{multirow}
\usepackage{color}
\usepackage{mathtools}
\usepackage{longtable}
\usepackage{comment}
\usepackage{amssymb}
\usepackage{pifont}
\usepackage{bm}
\usepackage[dvipsnames, table,xcdraw]{xcolor}
\usepackage[utf8]{inputenc}
\usepackage{orcidlink}
\usepackage{braket}
\usepackage{textcomp}
\usepackage{eurosym}
\usepackage{gensymb}

\newcommand{\UU}{Institute for Gravitational and Subatomic Physics (GRASP), Utrecht University, Princetonplein 1, 3584 CC Utrecht, The Netherlands}
\newcommand{\Nikhef}{Nikhef---National Institute for Subatomic Physics, Science Park 105, 1098 XG Amsterdam, The Netherlands}
\newcommand{\ORB}{Royal Observatory of Belgium, Avenue Circulaire, 3, 1180 Uccle, Belgium}
\newcommand{\UGent}{Department of Physics \& Astronomy, Ghent University, Proeftuinstraat 86, 9000 Ghent, Belgium}
\newcommand{\KUL}{Leuven Gravity Institute, KU Leuven, Celestijnenlaan 200D box 2415, 3001 Leuven, Belgium}

\newcommand{\EEKUL}{KU Leuven, Department of Electrical Engineering (ESAT), STADIUS Center for Dynamical Systems, Signal Processing and Data Analytics, B-3001 Leuven, Belgium}
\newcommand{\UCL}{Centre for Cosmology, Particle Physics and Phenomenology - CP3, Universit\'e Catholique de Louvain, Louvain-La-Neuve, B-1348, Belgium}
\newcommand{\CUHK}{Department of Physics, The Chinese University of Hong Kong, Sha Tin, Hong Kong}
\newcommand{\IoACam}{Institute of Astronomy, University of Cambridge, Cambridge, CB3 0HA, UK}
\newcommand{\KICC}{Kavli Institute for Cosmology, University of Cambridge, Cambridge, CB3 0EZ, UK}

\newcommand{\JHU}{William H. Miller III Department of Physics and Astronomy, Johns Hopkins University, 3400 N. Charles Street, Baltimore, MD 21218, USA}
\newcommand{\Soton}{School of Mathematical Sciences, University of Southampton, Southampton, SO17 1BJ, UK}

\begin{document}

\title{New hardware-accelerated and accurate waveform approximants for fast gravitational wave parameter estimation}

\author{Robin~Chan\,\orcidlink{0009-0004-1594-7501}}
\email{robin.chan@oma.be}
\affiliation{\ORB}
\affiliation{\UGent}

\author{Harsh Narola\,\orcidlink{0000-0001-9161-7919}}
\affiliation{\UU}
\affiliation{\Nikhef}

\author{Thomas C. K. Ng\,\orcidlink{0000-0002-9491-1598}}
\affiliation{\Nikhef}
\affiliation{\UU}

\author{Isaac~C.~F.~Wong\,\orcidlink{0000-0003-2166-0027}}
\affiliation{\KUL}
\affiliation{\EEKUL}

\author{Thibeau Wouters\,\orcidlink{0009-0006-2797-3808}}
\affiliation{\UU}
\affiliation{\Nikhef}

\author{Leonardo~Ricca\,\orcidlink{0009-0002-1638-0610}}
\affiliation{\UCL}

\author{Samson~H.~W.~Leong\,\orcidlink{0000-0003-0470-282X}}
\affiliation{\CUHK}

\author{Metha~Prathaban\,\orcidlink{0009-0004-1672-4086}}
\affiliation{\Soton}

\author{James~Alvey\,\orcidlink{0000-0003-2020-0803}}
\affiliation{\KICC}
\affiliation{\IoACam}

\author{Fabian~Gittins\,\orcidlink{0000-0002-9439-7701}}
\affiliation{\JHU}
\affiliation{\UU}
\affiliation{\Nikhef}

\author{Chris~Van~Den~Broeck\,\orcidlink{0000-0001-6800-4006}}
\affiliation{\UU}
\affiliation{\Nikhef}

\author{Bruno~Bertrand\,\orcidlink{0000-0003-4538-1452}}
\affiliation{\ORB}

\author{Archisman~Ghosh\,\orcidlink{0000-0003-0423-3533}}
\affiliation{\UGent}

\author{Justin~Janquart\,\orcidlink{0000-0003-2888-7152}}
\affiliation{\ORB}
\affiliation{\UCL}

\date{\today}

\begin{abstract}
    With the ever-increasing number of detections made by gravitational wave observatories, the improvement of detector sensitivity and the refinement of theoretical models, the computational cost of gravitational wave data analysis grows rapidly. To address this issue, we present the GPU-compatible \textsc{JAX} implementation of several state-of-the-art gravitational waveform models in the \textsc{ripple}
    library. This includes the first GPU-compatible and autodifferentiable implementation of \texttt{IMRPhenomXPHM} as well as the most recent phenomenological extension for matter effects, \texttt{Phenom\_NRTidalv3}. We show that the waveform implementations in \textsc{ripple} are consistent with their original \textsc{LAL} versions to machine precision in most cases, with the outliers being explained by algorithmic instabilities or the use of autodifferentiation. We obtain an $\mathcal{O}(10^2) - \mathcal{O}(10^3)$ acceleration over single-core CPU-based models when generating $10^6$ waveforms and can analyse GW170817 in $\sim 1.5$ hours with \texttt{IMRPhenomXP\_NRTidalv3} in conjunction with the \textsc{Jim} package, roughly $5\times$ faster than \textsc{bilby-dynesty} on 32 CPU cores. The accurate GPU-compatible implementation of the latest phenomenological waveforms provides a reliable baseline for future gravitational wave data analysis where scalability will be paramount. 
\end{abstract}

\maketitle

\section{Introduction} 
The LIGO–Virgo–KAGRA (LVK) detector network~\cite{LIGOScientific:2014pky,VIRGO:2014yos,KAGRA:2013rdx} has identified about $\sim 400$ gravitational wave (GW) signals from compact binary coalescences (CBCs) to date~\cite{LIGOScientific:2026sit}. These detections have enabled the pursuit of a range of scientific endeavours that were previously inaccessible, including but not limited to tests of general relativity in the strong-field regime~\cite{LIGOScientific:2026oim}, measurements of the cosmic expansion rate of the Universe~\cite{LIGOScientific:2026uyd}, constraints on the neutron star equation of state~\cite{PhysRevLett.121.161101}, and inference of the mass and redshift distribution of compact objects~\cite{LIGOScientific:2026ctl}. As current detectors' sensitivities improve and new detectors, such as LIGO-India~\cite{LIGOIndiaTechnicalDesign,Saleem:2021iwi}, join the network, the volume of detections will increase and the accuracy on CBC parameters is expected to improve by several tens of percent. With next-generation (XG) detectors, such as the Einstein Telescope (ET)~\cite{Hild:2008ng, Hild:2010id, Punturo:2010zz} and Cosmic Explorer (CE)~\cite{Reitze:2019iox, Evans:2021gyd, Evans:2023euw}, slated to enter service within the next decades, the detection rate of GWs will rise dramatically to $\mathcal{O}(10^5)$/yr. Moreover, the increased sensitivity of these XG observatories at low frequencies will increase the measurable duration of CBCs by 2-3 orders of magnitude for the lightest systems~\cite{ET:2025xjr} as well as generically increasing SNRs, posing serious challenges for the analysis of next-generation detections. Current parameter estimation (PE) methods have too high of a computational burden to practically tackle the volume, duration and SNRs of XG detections~\cite{Hu:2024mvn}, making novel, fast and accurate PE techniques imperative for the scientific success of these observatories.

PE is generally performed through stochastic sampling, where, for a single event, one generally needs to evaluate $\mathcal{O}(10^{6})$ likelihood samples. Its largest computational burden comes from the generation of the waveforms which describe the emission of gravitational radiation due to the merger of two compact objects. This generally corresponds to an approximate solution of the Einstein field equations for the problem at hand. These waveforms vary greatly in their complexity, with some being post-Newtonian (PN) expansions~\cite{Damour:2000zb, Buonanno:2009zt} for the quadrupolar radiation of aligned-spin binaries and others including precession~\cite{Schmidt2011,chatziioannouGravitationalWaveformsPrecessing2013,Hannam2014,Chatziioannou2017,yunPrecessingBinaryBlack2023,Colleoni2024} and higher-order modes (HOMs)~\cite{londonFirstHighermultipoleModel2018,IMRPhenomXHM,prattenComputationallyEfficientModels2021, Hamilton:2025xru}, or, in the case of neutron stars, accounting for matter effects~\cite{flanaganConstrainingNeutronStar2008a, dietrichImprovingNRTidalModel2019, dietrichMatterImprintsWaveform2019, abacNewRobustGravitationalWaveform2024}. Among the most accurate waveforms to date, there are the effective-one-body (EOB) models~\cite{Buonanno:1998gg,Ramos-Buades:2023ehm,Albanesi:2025txj} describing the inspiral-merger-ringdown dynamics and the numerical-relativity (NR) surrogate models~\cite{Varma:2019csw}, which are trained directly on NR data for the full waveform. These waveforms are computationally demanding, motivating the development of phenomenological waveforms which fit physical ansatzes to high-fidelity numerical data~\cite{Khan:2015jqa,prattenComputationallyEfficientModels2021,Hamilton:2025xru,abacNewRobustGravitationalWaveform2024}.

To address the computational cost of GW PE, one can use multibanding~\cite{Vinciguerra:2017ngf} and/or reduced order quadrature~\cite{Field:2011mf} for the gravitational waveforms or data compression techniques for the likelihood, such as reduced order quadrature~\cite{Smith:2016qas,Qi:2020lfr,Tiglio:2021ysj}, multibanding~\cite{Morisaki:2021ngj} or relative binning~\cite{Cornish:2010kf,Zackay:2018qdy,Cornish:2021lje,Leslie:2021ssu,Narola:2023men}. Recently, advances have also been made on the machine-learning front where the GW likelihood is learned on the fly~\cite{Graff:2011gv, Negri:2025cyc} or posteriors are directly mapped from GW data~\cite{Green:2020dnx,Green:2020hst,Dax:2021tsq,Dax:2024mcn}. While these posterior estimation methods can perform PE within seconds, they require extensive and long training of models tuned to specific tasks, although recent work has drastically improved the flexibility by using transformer architectures~\cite{Kofler:2025dux}.

In order to retain the flexibility of more ``classical'' inference methods, while accelerating the inference procedure, we can capitalise on the leaps in development of hardware-accelerators such as GPUs. These devices allow for the efficient parallel execution of code but require the entire codebase to be written in a GPU-compatible manner. \textsc{JAX} is a \textsc{Python}-based code package that allows for user-friendly GPU-compatibility and boasts features like just-in-time (JIT) compilation and autodifferentiation~\cite{AD_paper} (AD or ``autodiff''). JIT compiling (or ``jitting'') compiles the code, making it much faster for a machine to execute and AD can compute derivatives to machine precision at the cost of a single function evaluation. 
These features make it attractive for GW data analysis, where several samplers have already been developed in \textsc{JAX}, such as \textsc{FlowMC}~\cite{Wong2023}, \textsc{SHARPy}~\cite{Demasi:2026ltw} and those in the \textsc{blackjax} library~\cite{cabezasBlackJAXComposableBayesian2024}. To fully exploit the capabilities offered by \textsc{JAX}, one needs a complete end-to-end pipeline written in the language, going from waveform generation to sampling. This framework exists through the \textsc{Jim}\footnote{\texttt{\url{https://github.com/GW-JAX-Team/Jim}}}~\cite{Wong:2023lgb} (sampling) and \textsc{ripple}\footnote{\texttt{\url{https://github.com/GW-JAX-Team/ripple}}}~\cite{edwards2023rippledifferentiablehardwareacceleratedwaveforms} (waveforms) packages. It has already been successfully used to perform PE within minutes rather than hours for BBHs~\cite{Wong:2023lgb,Prathaban:2025qgg} and BNSs~\cite{woutersRobustParameterEstimation2025,Yallup:2026nqc} and study challenging lensing signals~\cite{Lin:2026igb}. 

However, these studies used simplified/outdated waveforms that lack important physics such as HOMs and precession, as well as recent advances in the modelling of tides for BNS mergers. Not including such physics in GW analyses has been shown to worsen the correspondence with NR~\cite{abacNewRobustGravitationalWaveform2024} or even bias PE~\cite{Varma:2016dnf,Kalaghatgi:2019log,Shaik:2019dym,Krishnendu:2021cyi,Chandramouli:2024vhw,Pratten:2020igi}. Recent developments on the \textsc{JAX}-waveforms front have focused on developing neural network NR surrogates~\cite{Purrer:2026wgp} and implementing frequency-domain waveforms in \textsc{ripple}~\cite{edwards2023rippledifferentiablehardwareacceleratedwaveforms} and \textsc{GWFast}~\cite{Iacovelli:2022mbg} and time-domain waveforms in packages such as \textsc{phentax}~\cite{Estelles:2020twz,garcíaquirós2025gpuacceleratedlisaparameterestimation} and \textsc{phenjax}~\cite{Begnoni:2026sfk}. In this work, we present the \textsc{JAX} implementation of several state-of-the-art frequency-domain gravitational waveforms available in the newest release of \textsc{ripple}, including the higher-mode precessing BBH waveform \texttt{IMRPhenomXPHM}~\cite{prattenComputationallyEfficientModels2021} and the most recent phenomenological BNS waveform extension \texttt{NRTidalv3}~\cite{abacNewRobustGravitationalWaveform2024}. We validate the accuracy of our adaptations in \textsc{ripple} with NR simulations and the original \textsc{LAL}-generated~\cite{lalsuite, swiglal} waveforms and compare the speed gained by generating waveforms on GPUs instead of CPUs. These tests serve as the standard with which we will benchmark future waveforms added to the \textsc{ripple} repository.

\section{Waveforms}

With the new release of \textsc{ripple}, we present the \textsc{JAX} implementation of several recent frequency-domain waveform models which include new physics over the previous releases. We detail these additions in this section. 

\subsection{Precession}

When the spins of the component objects are misaligned with the orbital angular momentum, the orbital plane precesses, modulating the amplitude and phase evolution of the GW~\cite{Schmidt2011,chatziioannouGravitationalWaveformsPrecessing2013,Hannam2014,Chatziioannou2017,Colleoni2024}, which breaks degeneracies between inclination and luminosity distance. For fields such as GW cosmology, this can provide a valuable tool for improved estimates of the Hubble-Lemaître constant~\cite{Vitale2018,yunPrecessingBinaryBlack2023}, where an accurate luminosity distance estimate is essential. Additionally, uncovering a subpopulation of precessing BBH systems can shed light on the mechanisms behind the formation of these objects~\cite{mapelliFormationChannelsSingle2021}.

By constructing a framework within which the approximate orbital motion of the binary is tracked, one can map aligned-spin waveforms to their precessing counterparts by rotating them over the appropriate time-dependent angles in what is referred to as ``twisting-up''~\cite{Schmidt2011,Boyle:2011gg,Schmidt:2012rh,Boyle:2013nka,Pan:2013rra}. These \emph{Euler angles} $\set{\alpha, \beta, \gamma}$ describe the rotation from the precessing to the inertial frame. We have implemented two descriptions for the evolution of these angles in \textsc{ripple}. The first is based on a next-to-next-to-leading order (NNLO) single-spin PN expression~\cite{Hannam2014, BohePv2} and is employed in several phenomenological models, such as \texttt{IMRPhenomPv2}~\cite{BohePv2}, which is now also available in \textsc{ripple}. The second makes use of the separation of scales between the radiation, orbital, and precessional time scales to employ \textit{multiple scale analysis} (MSA) to compute the evolution of the Euler angles~\cite{Chatziioannou2017, kleinGravitationalWaveformsPrecessing2013, chatziioannouGravitationalWaveformsPrecessing2013}. This provides a two-spin prescription of the system that is the default option in \textsc{LAL} for most precessing waveforms of the \texttt{IMRPhenomX}-family. We use the MSA prescription in our \texttt{IMRPhenomXP}~\cite{prattenComputationallyEfficientModels2021} implementation. The \textsc{LAL} implementation of MSA contains a fallback to NNLO when the prescription fails, which can happen at nearly-aligned spins and close to $q = 1$. This is currently not implemented in \textsc{ripple} as such conditionals can cause issues with jitting. We have not found this to be a significant issue in our testing and in a PE setting, but we do plan to include the NNLO-fallback in a future release. Finally, it is also possible to explicitly evolve the spin-precession equations that describe the evolution of the Euler angles through time~\cite{Sturani_ST,yunPrecessingBinaryBlack2023,Colleoni2024}. This was done in the most recent LVK catalogue~\cite{LIGOScientific:2026wfs}, with the \emph{SpinTaylor} description~\cite{Colleoni2024} for the \texttt{IMRPhenomXPHM}~\cite{prattenComputationallyEfficientModels2021} approximant. We do not expect its speedup due to parallelisation on a GPU to be significant as it requires numerical integration. However, we do anticipate a speedup and increase in accuracy due to the use of AD instead of a finite-differencing scheme. We leave the addition of SpinTaylor to \textsc{ripple} for future work.

\subsection{Higher-Order Modes}

GW emission is typically described by a decomposition of the gravitational radiation into spherical harmonics. Previously implemented models in \textsc{ripple} only compute the dominant $(l,m) = (2,2)$ mode. However, for certain systems, such as those at high mass ratios, HOMs can become important for unbiased PE~\cite{Varma:2016dnf,Kalaghatgi:2019log,Shaik:2019dym}. HOMs can also help break certain parameter degeneracies due to the different response of the HOMs to, for example, the inclination angle of the binary~\cite{Mills:2020thr,CalderonBustillo:2020kcg,Mascioli:2025cnw}.

We implement \texttt{IMRPhenomHM}~\cite{londonFirstHighermultipoleModel2018} and \texttt{IMRPhenomXHM}~\cite{IMRPhenomXHM}, two aligned-spin waveforms incorporating such HOMs. \texttt{IMRPhenomHM} is based on the analytic relationships between Post-Newtonian (PN) and BH perturbation theory to map the dominant (2,2)-mode described by \texttt{IMRPhenomD}~\cite{Husa:2015iqa,Khan:2015jqa} to its subdominant counterparts~\cite{londonFirstHighermultipoleModel2018}. \texttt{IMRPhenomXHM} utilises closed-form expressions for the subdominant modes, derived in a similar fashion to \texttt{IMRPhenomXAS}~\cite{IMRPhenomXHM,prattenSettingCornerstoneIMRPhenomX2020}. Applying the twisting-up procedure to \texttt{IMRPhenomXHM} yields the precessing, HOM waveform \texttt{IMRPhenomXPHM}~\cite{prattenComputationallyEfficientModels2021}.

\subsection{Tides}

When analysing CBCs containing at least one neutron star, one needs to account for the effect of tides on the GW emission. When placed in an external quadrupolar gravitational field of a companion $\mathcal{E}_{ij}$, the neutron star will develop an induced quadrupole moment $Q_{ij}$~\cite{flanaganConstrainingNeutronStar2008a, dietrichMatterImprintsWaveform2019, dietrichImprovingNRTidalModel2019}. To linear order, they are connected by the tidal deformability $\lambda$: $Q_{ij} = -\lambda \mathcal{E}_{ij}$. This quantity is related to the tidal Love number $k_2$ through the relation $\lambda = \frac{2}{3} k_2 R^5$, where $R$ is the star's radius. It is common to work with the dimensionless tidal deformability $\Lambda = \lambda M^{-5}$ which enters the waveform at the fifth PN order ($\propto (v/c)^{10}$)~\cite{flanaganConstrainingNeutronStar2008a}, with $M$ the neutron star's mass. In the rest of this work, we will refer to the dimensionless quantity $\Lambda$ as the tidal deformability. 

The tidal models add extra phasing and amplitude corrections to baseline BBH models to account for the tidal effects of finite-size compact objects. The most recent model, \texttt{Phenom\_NRTidalv3}~\cite{abacNewRobustGravitationalWaveform2024}, also accounts for the excitation of the fundamental oscillation mode of the neutron star. As new additions to the BNS family of models in \textsc{ripple}, we present the implementation of \texttt{IMRPhenomPv2\_NRTidalv2}, \texttt{IMRPhenomXAS\_NRTidalv3} and \texttt{IMRPhenomXP\_NRTidalv3}.

Finally, we also implement \texttt{IMRPhenomNSBH}~\cite{PhysRevD.101.124059} to describe neutron star-black hole (NSBH) mergers.

\section{Validation}

\begin{figure*}[t]
    \centering
    \includegraphics[width=\linewidth]{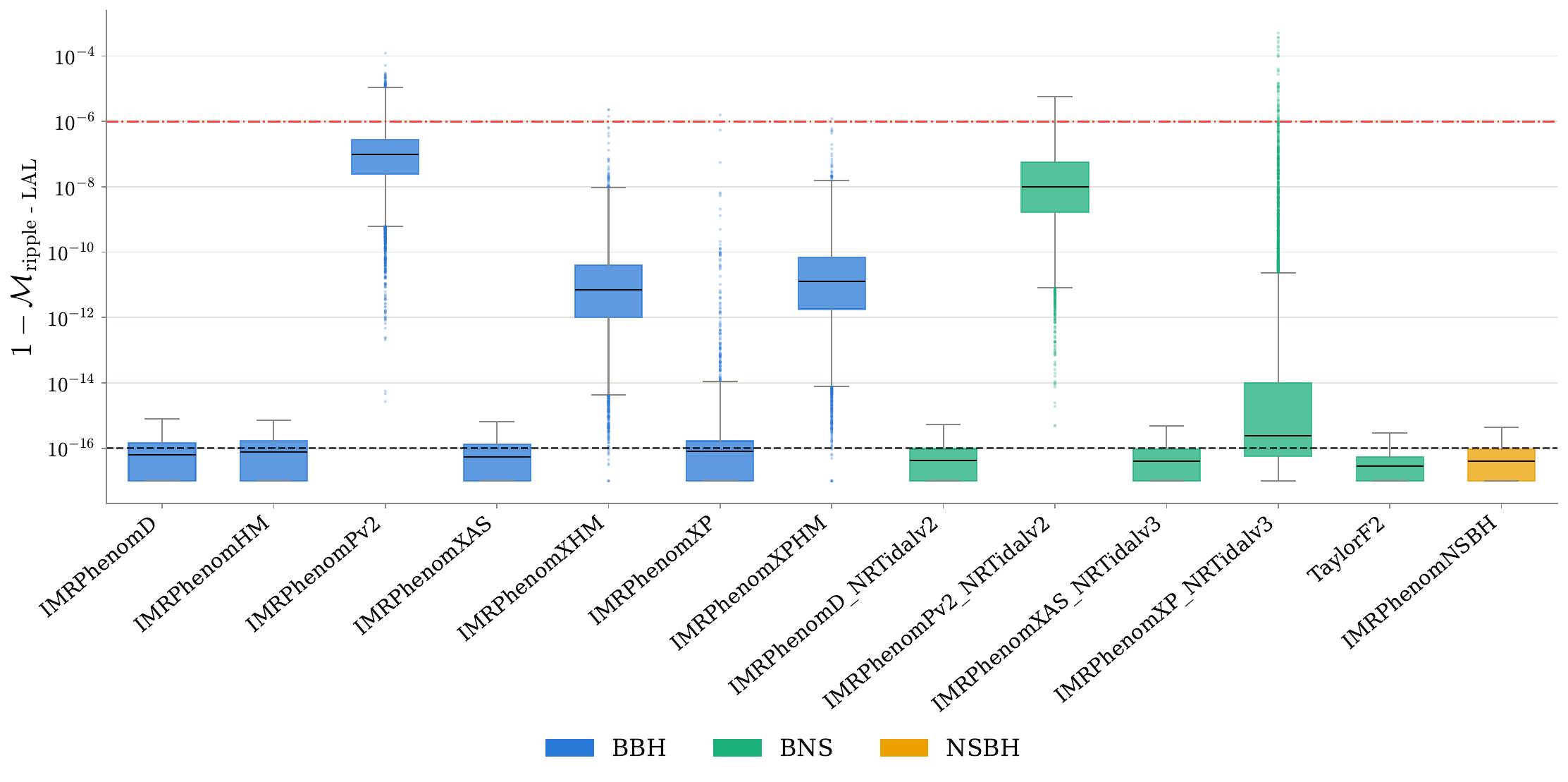}
    \caption{Distributions of the mismatch between the phenomenological waveforms in \textsc{ripple} and their original \textsc{LAL} implementations shown as box plots. Outliers are shown as individual points when they lie beyond $1.5\times$ the interquartile range above or below the box. The horizontal dashed line indicates the machine precision floor at $10^{-16}$. The red dashed line indicates the XG precision threshold at $10^{-6}$.}
    \label{fig:mismatches}
\end{figure*}

We assess the accuracy of our waveform implementations in \textsc{JAX} through the mismatch $1 - \mathcal{M}$, with the match $\mathcal{M}$ defined as:
\begin{equation}
    \mathcal{M} = \frac{\braket{h_1 | h_2}}{\sqrt{\braket{h_1 | h_1}\braket{h_2 | h_2}}},
\end{equation}
where $\braket{.|.}$ indicates the noise-weighted inner product between two waveforms $h_i$:

\begin{equation}
    \braket{h_1 | h_2} = 4 \text{Re} \int_{f_{\text{min}}}^{f_{\text{max}}} \frac{\tilde{h}_1(f) \tilde{h}^*_2(f)}{\tilde{S}_n(f)} \text{d}f \, .
\end{equation}

In our testing, we use the ET-D power spectral density~\cite{Hild:2010id} for the mismatch calculation. $\mathcal{M}$ is usually maximised over time and phase of coalescence. We choose to not perform this procedure, as to obtain a more conservative estimate of our waveform accuracies. For clarity in our figures, we denote the two models in the match calculation with a subscript: $\mathcal{M}_{h_{1} - h_2}$.

\subsection{Comparison to \textsc{LAL}}

We generate $10{,}000$ random waveforms from a representative sampling space detailed in Table~\ref{tab:parameters} and compute the mismatch between \textsc{LAL} and \textsc{ripple}. The spin priors used for BNS waveforms are deliberately chosen low, as currently observed pulsars in BNS systems are not seen, nor expected, to have high spins~\cite{Zhu:2017znf,Stovall:2018ouw}. Possible equations of state (EOS) also place limits on the maximum spin of a NS~\cite{haenselKeplerianFrequencyUniformly2009}. Angular quantities are sampled from the appropriate distributions and for precessing systems we choose a uniform prior for the spin magnitude $a_i$ between 0 and the upper bounds of the spins in Table~\ref{tab:parameters}.

\begin{table}[!htp]\centering\small
    \caption{Parameter ranges for the component masses $m_i$, spins $a_i$ and luminosity distance $d_L$ used in the mismatch comparison of Fig.~\ref{fig:mismatches}. For the intrinsic parameter ranges of NSBH systems we denote the primary's (BH) parameters first with the secondary's (NS) below.}\label{tab:parameters}
    \begin{tabular}{c|c|c|c}
    &\textbf{BBH} &\textbf{BNS} &\textbf{NSBH} \\\hline
    $m_i$ [M$_\odot$] &[5, 100] &[0.5, 3] &[3, 40]\\ 
    &&&[1,3]\\
    $a_i$ &[-0.99, 0.99] &[-0.05, 0.05] &[-0.99,0.99]\\ 
    &&&[-0.05,0.05]\\
    $d_L$ [Mpc] &[100, 3000] &[30, 500] &[30, 500]\\
    \hline
    \end{tabular}
\end{table}


A sufficient criterion for the accuracy of a waveform such that it will not bias PE at the $1\sigma$-level, is given by~\cite{Chatziioannou2017,Lindblom_2008,Flanagan_1998,Purrer:2019jcp}:
\begin{equation}
    1 - \mathcal{M} < \frac{D}{2\rho^2} \, .
\end{equation}
where $D$ is a factor that differs between references, but can be related to the number of parameters of the waveform model. $\rho = \sqrt{\braket{h_l | h_l}}$ is the optimal SNR and $h_l$ is the LAL waveform. For current-generation detectors this leads to the condition that the mismatch between \textsc{ripple} and \textsc{LAL} needs to be less than $\sim \mathcal{O}(10^{-2}) - \mathcal{O} (10^{-3})$ whereas for XG this threshold lies around $\sim \mathcal{O}(10^{-6}) - \mathcal{O}(10^{-7})$.

We use a frequency grid with $f_{\text{min}} = 5$ Hz and $f_{\text{max}} = 2048$ Hz for BBHs and 4096 Hz for NSBHs and BNSs. The duration of the signal is set to 32 s for BBHs and 128 s for BNSs and NSBHs. Fig.~\ref{fig:mismatches} shows the resulting mismatches with respect to their original \textsc{LAL} implementations, which had multibanding disabled. While most mismatches lie near machine precision, there are a few outliers. Waveforms based on \texttt{IMRPhenomPv2} show a large median mismatch around $\sim 10^{-7}$. This is due to a different handling of the coalescence-time in \textsc{ripple}, where we rely on the AD capabilities of \textsc{JAX} instead of finite differencing a phase spline as \textsc{LAL} does. While finite differencing is less precise than AD, it still forms the reference for our comparison. We detail the precise differences that AD leads to in App.~\ref{apdx:ad}.

Both \texttt{IMRPhenomXP} and \texttt{IMRPhenomXP\_NRTidalv3} exhibit long tails in their mismatch distributions, with 57 (0.6\%) of the latter's samples above the XG precision threshold. The MSA prescription for the evolution of the Euler angles is known to become unstable at nearly-aligned spins~\cite{Chatziioannou2017, kesdenEffectivePotentialsMorphological2015, gerosaPrecessionalInstabilityBinary2015}. However, it is not this instability that is driving the mismatch tail with respect to \textsc{LAL}, but rather an instability in the computation of the roots of a cubic at nearly-aligned spins. We have opted for a different, more stable, root finding method, which we document in App.~\ref{apdx:msa}. This difference drives the observed mismatch tail for precessing waveforms using the MSA prescription.

\begin{figure}[h]
    \centering
    \includegraphics[width=\linewidth]{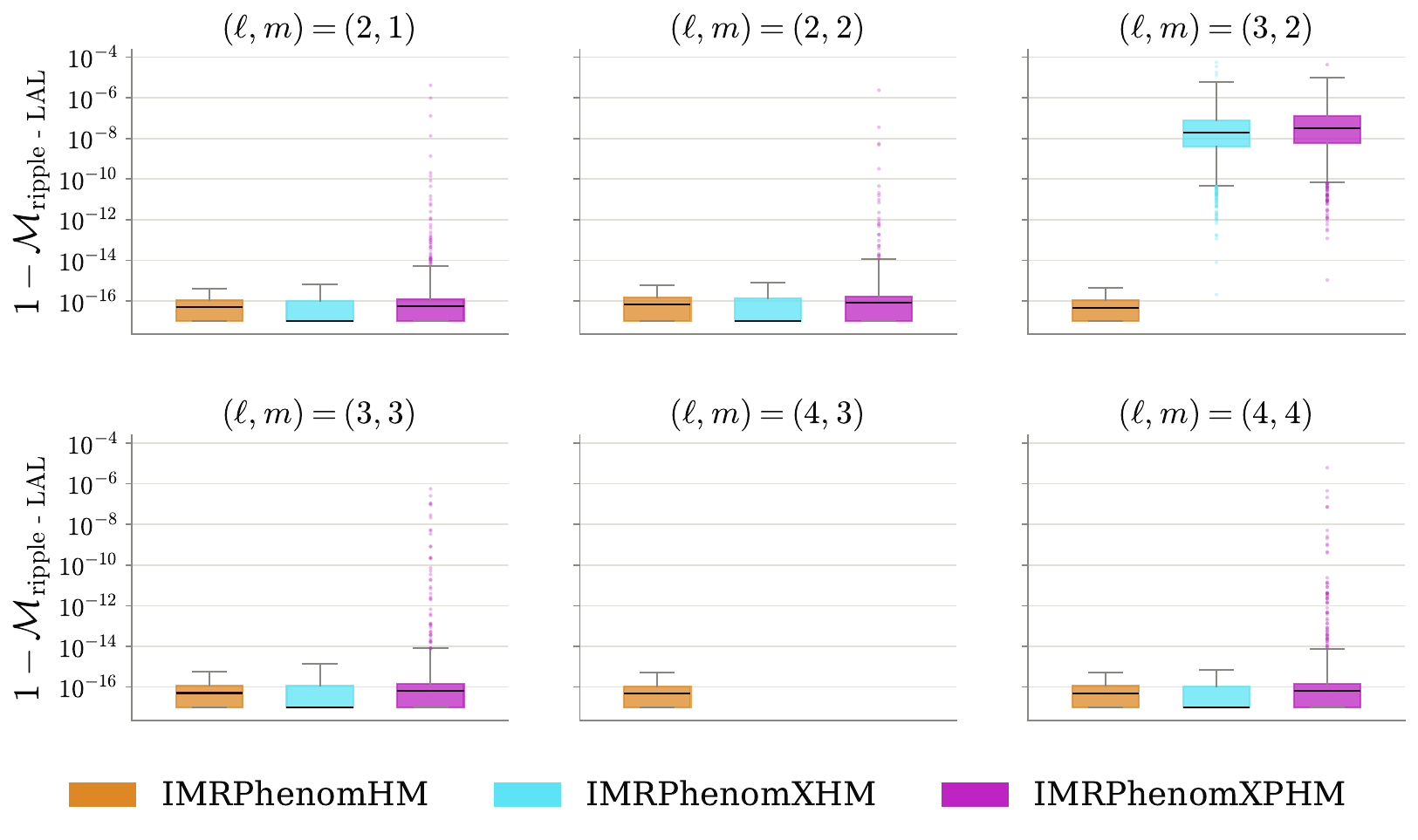}
    \caption{Mismatches of the individual modes included in the \textsc{ripple} higher-order mode waveforms. We clip the mismatch values at the low end to $10^{-17}$. \texttt{IMRPhenomXHM} and \texttt{XPHM} do not model the $(4,3)$-mode, hence they are not shown. The tails in the \texttt{IMRPhenomXPHM} mode mismatches are due to the MSA root solver instability detailed in App.~\ref{apdx:msa}.}
    \label{fig:mode-mismatches}
\end{figure}

For the waveforms containing HOMs, we also assess the mismatches on a mode-by-mode basis. Fig.~\ref{fig:mode-mismatches} shows that the individual modes in \textsc{ripple} match \textsc{LAL} at machine precision, with the exception of the $(3, 2)$ mode. This mode is significantly affected by mode-mixing~\cite{IMRPhenomXHM} in the ringdown, where a spheroidal harmonics basis is employed in the computation of its phase derivative. Its higher mismatch is explained by the use of AD in \textsc{ripple} and finite differencing in \textsc{LAL} to compute the first and second frequency derivatives of the $(3, 2)$ mode that are used in the constraints when transforming back to the spherical harmonics base~\cite{IMRPhenomXHM}.

\subsection{Comparison to NR}

As a second check for the physical validity of our waveform implementations, we compare the \textsc{ripple} waveforms against NR simulations. We use the SXS and CoRE catalogues to validate our BBH, NSBH and BNS waveform implementations.

\subsubsection{BBH/NSBH-SXS}

We use the non-eccentric, undeprecated entries in the SXS catalogue~\cite{scheel_2025} to evaluate our implementation of BBH waveforms. We split the catalogue into precessing- and aligned-spin sub-catalogues, based on the criterion employed by the SXS catalogue for aligned-spin systems:

\begin{equation}
    \chi_{1,\perp}^{\text{ref}} + \chi_{2,\perp}^{\text{ref}} < 10^{-3} \
\end{equation}

We fix the mass scale to $60$ M$_\odot$ and set $f_{\text{min}}$ to the starting frequency of each NR waveform. We evaluate the waveforms at face-on and $60\degree$-inclinations. For waveforms containing HOMs, we select the appropriate modes from the NR simulation. 
\begin{figure}[t]
    \centering
    \includegraphics[width=\linewidth]{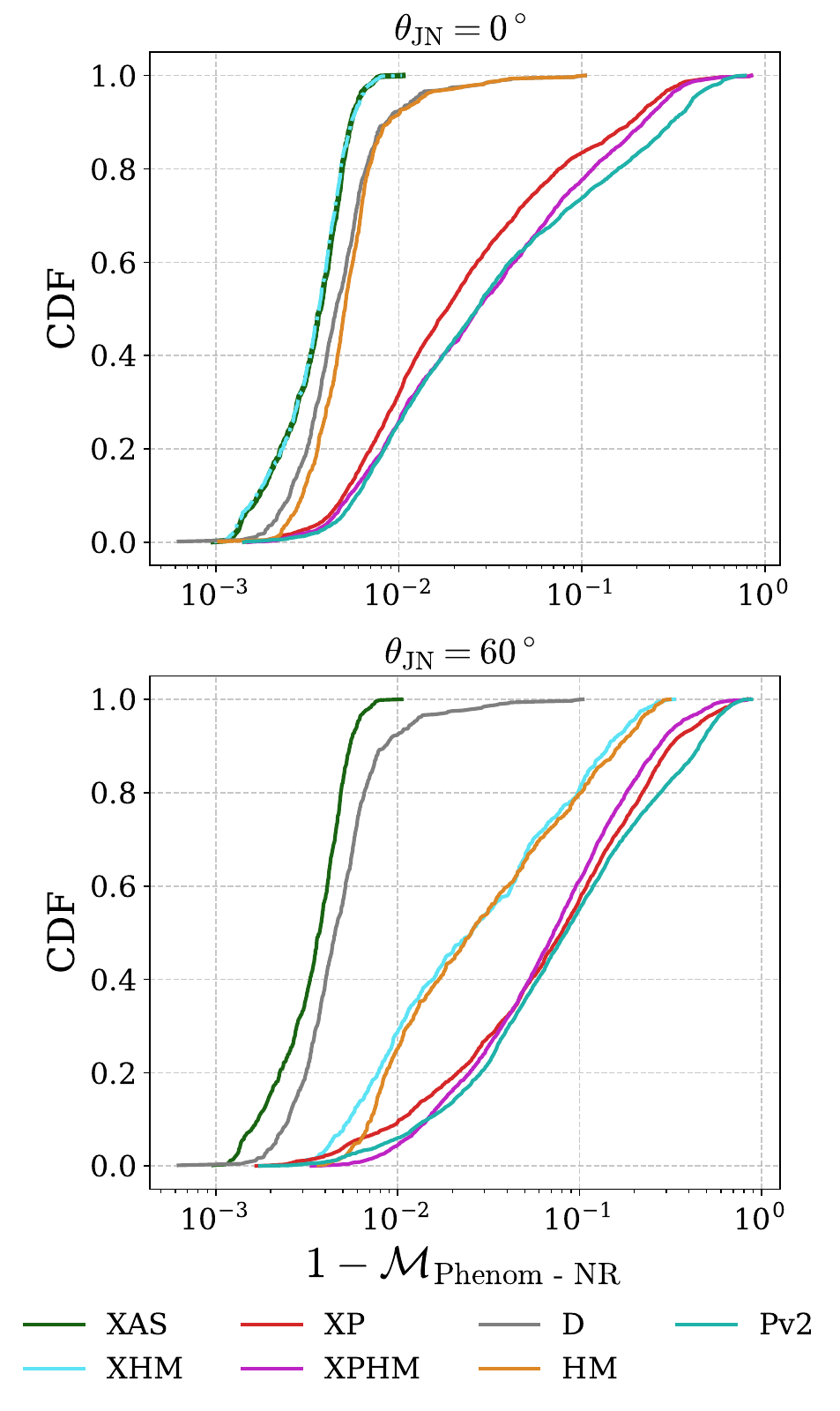}
    \caption{CDF of the mismatches between the SXS BBH catalogue and phenomenological waveforms in \textsc{ripple}. The top panel shows the mismatch CDF for face-on inclinations, the bottom panel for $60\degree$. \texttt{IMRPhenomXHM} is dashed-dotted in the top panel to not obscure the CDF of \texttt{IMRPhenomXAS}, which models the (2,2)-mode of \texttt{IMRPhenomXHM}.}
    \label{fig:SXS comparison}
\end{figure}
Contrary to the mismatch comparison between \textsc{LAL} and \textsc{ripple}, we now maximise over time and phase of coalescence as well as numerically optimising over the polarisation angle for precessing systems, following the procedure described in Ref.~\cite{Harry:2016ijz}. We show the mismatch CDF of each waveform against NR in Fig.~\ref{fig:SXS comparison}. The mismatches are relatively high due to our comparison accounting for just the NR simulations, which describe the final cycles of a waveform which are the least well-modelled by waveform approximants.
We do observe expected scaling with respect to the inclination angle. At zero-inclination, the (2,2)-mode is dominant and the aligned-spin HOM waveforms coincide with their (2,2)-mode counterparts. At $\theta_{JN} = 60\degree$, the CDFs of \texttt{IMRPhenomHM} and \texttt{IMRPhenomXHM} depart from their (2,2)-mode counterparts, tending towards higher mismatches as the observed waveform has more significant contributions from HOMs, which are not as well-modelled as the (2,2)-mode. The precessing waveforms are much less sensitive to the inclination than the aligned-spin waveforms as the inclination angle of the binary varies in time.

As the SXS catalogue contains 9 aligned-spin NSBH waveforms, we report their mismatches with \textsc{ripple}'s \texttt{IMRPhenomNSBH} in Table~\ref{tab:nsbh_mismatch}. We set a $60\degree$ inclination for the systems in this comparison to include both GW polarisations of this (2,2)-mode waveform in an uneven manner.

\begin{table}[!t]\centering\small
    \caption{Mismatches between \texttt{IMRPhenomNSBH} in \textsc{ripple} and the aligned-spin SXS NSBH waveforms.}\label{tab:nsbh_mismatch}
    \begin{tabular}{r|ccccccccc}\toprule
    SXS:BHNS:000X &1 &2 &3 &4 &5 &6 &7 &8 &9 \\\cmidrule{1-10}
    $\log_{10} (1 - \mathcal{M})$ & -2.1 &-2.1 &-1.8 &-1.9 &-1.1 &-2.3 &-1.9 &-2.1 &-2.2 \\
    \bottomrule
    \end{tabular}
\end{table}

\subsubsection{BNS-CoRE}

\begin{figure}[t]
    \centering
    \includegraphics[width=\linewidth]{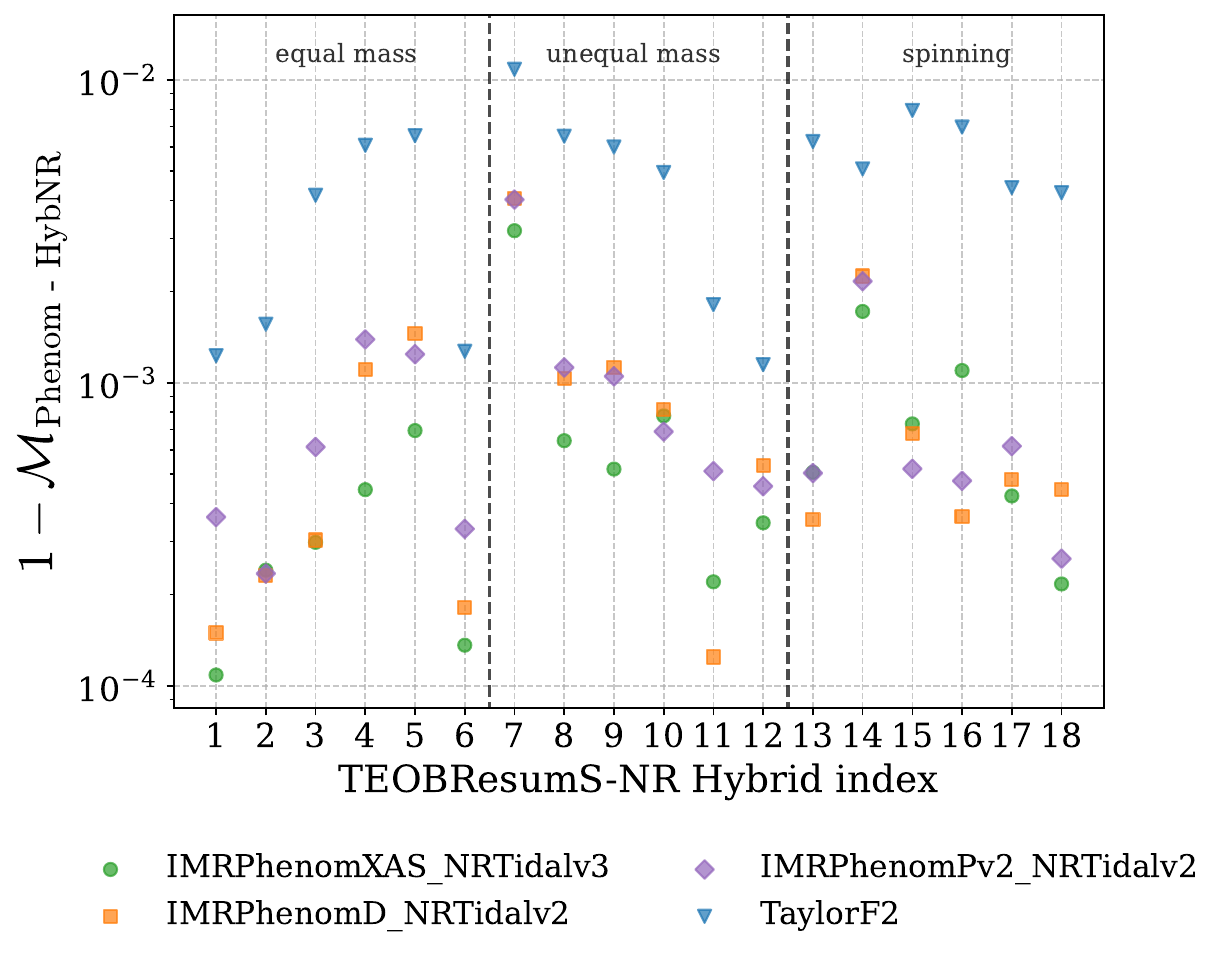}
    \caption{Mismatches between phenomenological BNS waveforms in \textsc{ripple} and TEOBResumS-NR hybrids.}
    \label{fig:BNS NR comp}
\end{figure}

To compare BNS waveforms, we use the 18 TEOBResumS-NR hybrids available in the CoRE catalogue~\cite{Gonzalez_2023, Nagar_2018, Dudi_2018}. We do not test the implementation of \texttt{IMRPhenomXP\_NRTidalv3} against these hybrids as they describe aligned-spin systems. Furthermore, \texttt{IMRPhenomXP\_NRTidalv3} was not calibrated against precessing NR simulations. Instead, it applies the twisting up procedure to the \texttt{IMRPhenomXAS\_NRTidalv3} waveform. Our results are displayed in Fig.~\ref{fig:BNS NR comp}, which firstly shows mismatches comparable to those in Ref.~\cite{dietrichImprovingNRTidalModel2019} for \texttt{IMRPhenomD\_NRTidalv2} and \texttt{IMRPhenomPv2\_NRTidalv2}. Secondly, \texttt{IMRPhenomXAS\_NRTidalv3} shows better agreement with most of these hybrids than older \texttt{Phenom\_NRTidalv2}-based versions or pure inspiral waveforms like \texttt{TaylorF2}, which is to be expected from a more recent waveform model. These results indicate that our implementations are physically consistent with NR, despite the high mismatches seen with \textsc{LAL} for a waveform like \texttt{IMRPhenomPv2\_NRTidalv2}.

\section{Speedup compared to \textsc{LAL}}

\begin{table}[t]
    \centering
    \caption{Runtimes and speedup of ripple on an NVIDIA A100 GPU over \textsc{LAL} on 32 CPU cores when generating $10^6$ 4-second waveforms for BBHs and 128-second waveforms for BNSs and NSBHs. The right column gives an estimate of the number of CPU cores needed to match the A100 performance.}
    \label{tab:ripple-speedup}
    \begin{tabular}{l|ccc}
        \toprule
        BBH (4s) & 
        \begin{tabular}{@{}c@{}}GPU run-\\ time (s)\end{tabular} &
        \begin{tabular}{@{}c@{}}Speedup over \\ 32 cores\end{tabular} & \begin{tabular}{@{}c@{}}Equivalent \\ \#cores \end{tabular}\\
        \midrule
        \texttt{IMRPhenomPv2}              & 5.9  & 4.7$\times$ & 147 \\
        \texttt{IMRPhenomD}                & 3.5  & 4.0$\times$ & 125 \\
        \texttt{IMRPhenomHM}               & 46   & 15$\times$  & 461 \\
        \texttt{IMRPhenomXAS}              & 2.6  & 6.0$\times$ & 186 \\
        \texttt{IMRPhenomXHM}              & 10   & 5.8$\times$ & 181 \\
        \texttt{IMRPhenomXP}               & 16   & 4.5$\times$ & 139 \\
        \texttt{IMRPhenomXPHM}             & 118  & 3.3$\times$ & 102 \\
        \hline
        BNS + NSBH (128s) &&&\\
        \hline
        \texttt{TaylorF2}                  & 11   & 66$\times$  & 2{,}055 \\
        \texttt{IMRPhenomNSBH}             & 116  & 28$\times$  & 863 \\
        \texttt{IMRPhenomD\_NRTidalv2}     & 165  & 12$\times$  & 366 \\
        \texttt{IMRPhenomPv2\_NRTidalv2}   & 238  & 18$\times$  & 552 \\
        \texttt{IMRPhenomXAS\_NRTidalv3}   & 149  & 5.6$\times$ & 177 \\
        \texttt{IMRPhenomXP\_NRTidalv3}    & 499  & 4.9$\times$ & 153 \\
        \bottomrule
    \end{tabular}

\end{table}

By enabling native GPU support, \textsc{JAX} code can be easily executed in parallel. In the context of PE, for example, this means that many chains of a sampler can be run in parallel at virtually no additional cost. To showcase the speedup of \textsc{JAX}-based waveforms, we measure the time it takes to generate $10^6$ 4-second BBH waveforms and 128-second BNS/NSBH waveforms. While this constitutes a short signal for next-generation detectors, we use it to illustrate the capabilities of a GPU to process large amounts of data in parallel. We benchmark \textsc{ripple} on a single A100 GPU and \textsc{LAL} on 32 AMD EPYC 7643 CPU cores. The results of this test can be used to estimate the single core runtime, which provides us with a lower bound on the number CPU cores needed to match the A100's runtime, as one would need to also account for the cost of parallelising over many cores.
Table \ref{tab:ripple-speedup} shows that \textsc{ripple} on an A100 GPU is $\sim 3$ times faster at evaluating $10^6$ \texttt{IMRPhenomXPHM} waveforms than \textsc{LAL} on 32 CPU cores. For the cheapest waveform available in \textsc{ripple}, TaylorF2, we observe a $\sim 66$-fold acceleration against the 32-core execution time. In order to match the speed of generating waveforms on a single A100 GPU, one would need to parallelise over hundreds to thousands of CPU cores, where additional complexities due to data allocation and distribution can impact runtimes. 


We emphasize that the speedup factors quoted here are only applicable to waveform generation. In a full PE setting, sampler configurations may play a more significant role in determining the runtime than just the waveform generation. Where speedups as seen in this paper can be expected is in the large-scale generation of gravitational waveforms from populations, mock data challenges, template bank generation, or training of machine-learning models, for example.

\section{Parameter estimation}

\textsc{ripple} can be used in conjunction with the \textsc{JAX}-based GW inference library \textsc{Jim}~\cite{Wong2023} to perform PE. \textsc{Jim} supports a host of samplers available in the \textsc{blackjax}~\cite{cabezasBlackJAXComposableBayesian2024} library, as well as several custom samplers such as \textsc{FlowMC}~\cite{Wong:2023lgb} and the nested blocked-Gibbs sampler SwiG~\cite{Yallup:2026nqc}.

\begin{figure*}
  \includegraphics[width=\textwidth]{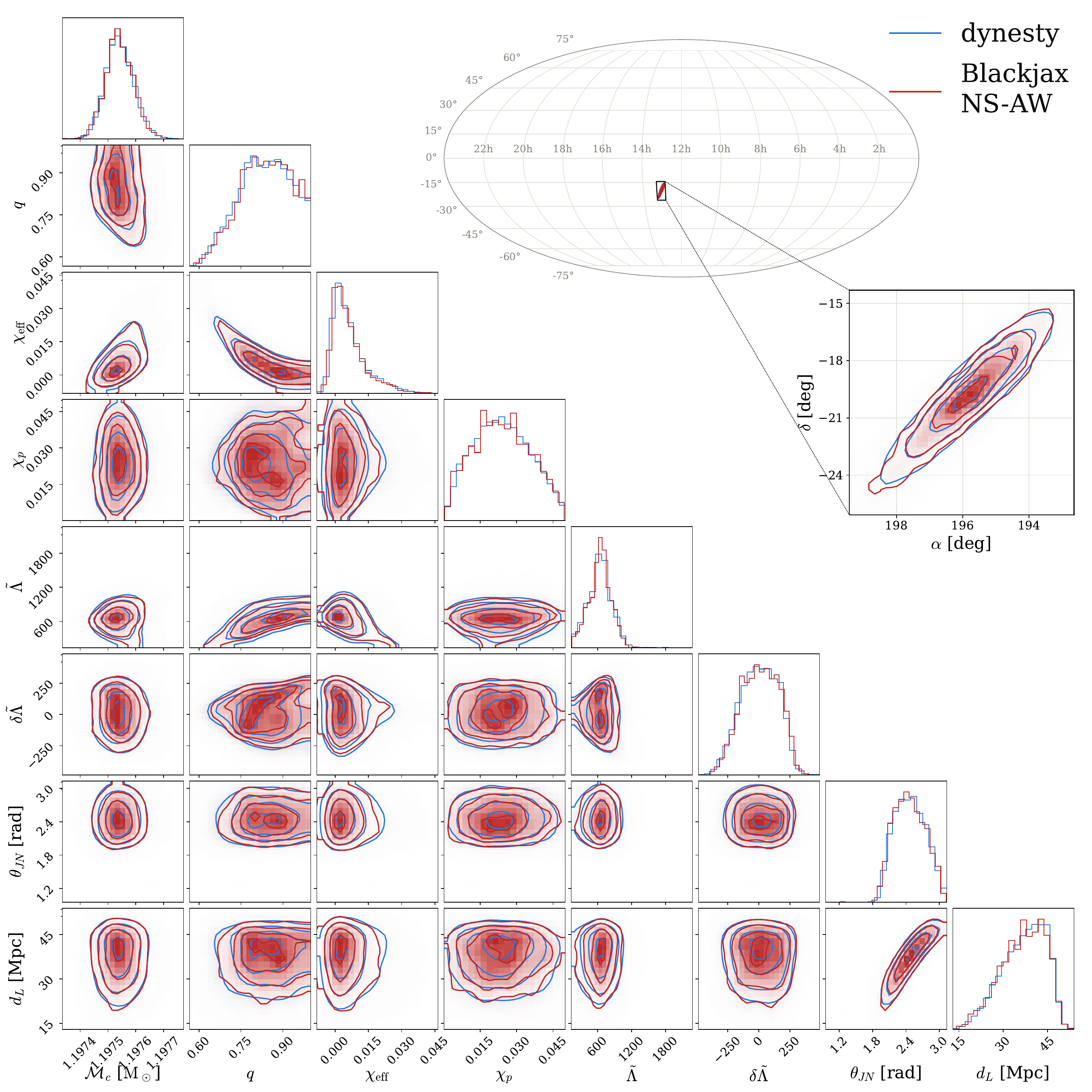}
  \caption{Full Bayesian posterior for GW170817 obtained with \textsc{bilby} (blue) and \textsc{Jim} (red) using \texttt{IMRPhenomXP\_NRTidalv3}. The \textsc{Jim} posterior was mapped in $\sim 1.5$ hours of sampling time, roughly $5\times$ faster than \textsc{bilby}. We omit the $\Delta t_c$, $\phi_c$ and $\psi$ posteriors from the corner plot for clarity, but they are also consistent with the \textsc{bilby} posteriors.}
  \label{fig:bns_posterior}
\end{figure*}

As an illustrative example, we reanalyse GW170817~\cite{LIGOScientific:2017vwq,LIGOScientific:2019lzm}, the first GW signal ever detected from the merger of a BNS, with \textsc{bilby}~\cite{bilby_paper, bilby_doi} and \textsc{Jim} using the \texttt{IMRPhenomXP\_NRTidalv3} waveform approximant. For a thorough assessment of \textsc{Jim}'s performance and consistency with respect to \textsc{bilby}, we refer the reader to Ref.~\cite{jim_paper}, where the full GWTC-4.0 catalogue~\cite{GWTC-4-catalogue} is reanalysed with \textsc{Jim}. To ensure the use of exactly the same data for both analyses, we pull the glitch-subtracted data from GWOSC~\cite{Vallisneri:2014vxa} for GW170817 with the PSD estimated from a 2048 s window before the event with \textsc{gwpy}~\cite{gwpy}. For this analysis, we employ the \textsc{bilby-dynesty}~\cite{Speagle_2020, sergey_koposov_2026_21417233} nested sampler with 2500 live points on 32 CPU cores where we make use of relative binning~\cite{relbin_bilby} with the phase error within one bin set to $\epsilon = 0.01$. We use the following uniform priors: $\mathcal{M}_c \in [1.185, 1.210]$ M$_{\odot}$, $q \in [0.125, 1.0]$, $a_i \in [0, 0.05]$, $\Lambda_i \in [0, 5000]$, $d_L \in [10, 100]$ Mpc, $\Delta t_c \in [-0.1, 0.1]$ s. For all angular quantities we sample from the appropriate default priors. We use almost identical settings in \textsc{Jim} on an A100 GPU with the \textsc{blackjax NS-AW}~\cite{Prathaban:2025qgg} sampler, which was designed to emulate the acceptance-walk sampling kernel used in \textsc{dynesty}. At each iteration of the sampler, half the live points are removed instead of a single one to make the nested sampling algorithm more amenable to parallelisation. This leads to a lower effective number of live points compared to \textsc{dynesty} by a factor of $\sim 2\ln{2}$~\cite{Prathaban:2025qgg}. For a fair comparison, we multiply the number of live points used in \textsc{Jim} by $2\ln{2} \approx 1.4$ to 3500. The full \textsc{dynesty} and \textsc{Jim} posteriors were obtained in $~\sim 7.5$ and $~\sim 1.5$ hours of sampling time, respectively. The posteriors in Fig.~\ref{fig:bns_posterior} are nearly identical to each other, with differences likely attributable to the different handling of sampler seeds.

\section{Conclusion}

We have extended the \textsc{JAX} waveform library \textsc{ripple} with several state-of-the-art phenomenological waveforms, including the first GPU-compatible implementation of \texttt{IMRPhenomXPHM} and the \texttt{Phenom\_NRTidalv3} tidal extension. We have assessed the accuracy of our waveform implementations and found that they agree with their original \textsc{LAL} counterparts at machine precision in many cases. While there are some outliers to this trend, their origin can be attributed to the use of AD in \textsc{JAX} or algorithmic instabilities that will be remedied with newer treatments of precession, such as SpinTaylor, in a future release of \textsc{ripple}.

We compare the waveforms in \textsc{ripple} against two NR catalogues. For BBHs, we test against SXS, where we find consistent scaling with the inclination angle and waveforms containing HOMs and/or precession. Our BNS waveform implementations are tested against 18 TEOBResumS-NR hybrids, yielding consistent results with literature for \texttt{Phenom\_NRTidalv2}-based waveforms as well as showing the improvement of \texttt{IMRPhenomXAS\_NRTidalv3} over its predecessors.

We have benchmarked the speed of the waveforms in \textsc{ripple} on an NVIDIA A100 GPU against CPU-based waveform generation by generating $10^6$ 4-second BBH and 128-second BNS/NSBH waveforms. We achieve a $\sim 4.9\times$ speedup compared to \textsc{LAL} on 32 cores for \texttt{IMRPhenomXP\_NRTidalv3} and a $~\sim 3\times$ speedup for \texttt{IMRPhenomXPHM}. We also test our implementation of \texttt{IMRPhenomXP\_NRTidalv3} in a PE setting by analysing GW170817 with \textsc{Jim} and \textsc{bilby}. We use \textsc{blackjax NS-AW} to emulate the \textsc{bilby-dynesty} sampling kernel and obtain a full posterior in $\sim 1.5$ ($\sim 7.5$) hours of sampling with \textsc{Jim} (\textsc{bilby}).

\textsc{ripple} provides the GW community with accurate \textsc{JAX}-compatible waveforms, allowing for the full exploitation of GPU-hardware in parameter estimation in codes like \textsc{Jim} or \textsc{bilby-JAX} and the rapid generation of large volumes of waveforms for population studies, mock data challenges and template banks. Thanks to the autodifferentiability of \textsc{JAX}-based codes, one can also cheaply evaluate derivatives at machine precision, which enables the efficient and accurate computation of Fisher matrices~\cite{edwards2023rippledifferentiablehardwareacceleratedwaveforms,Iacovelli:2022mbg} for experimental design studies and the use of gradient-based optimisers to train machine-learning methods for GW analyses as well as allowing for a more accurate calibration of waveform models to NR~\cite{Lam:2023oga}. In the future, we anticipate the additions of more robust precession prescriptions, effective-one-body waveforms and further NR surrogates to the \textsc{JAX}-waveform ecosystem, opening up more avenues for GPU-based GW analyses.

\section{Acknowledgements}
We thank Zipeng Wang for contributions in the development of the IMRPhenomPv2 waveform model and Maria Haney, Suzanne Lexmond, Tim Dietrich and Adrian Abac for fruitful discussions on this work. 

R.C., B.B., and J.J.~are supported by the Royal Observatory of Belgium. R.C.~and A.G.~are supported by the Fonds Wetenschappelijk Onderzoek (FWO) research project G0A5E24N and the FWO International Research Infrastructure (IRI) project I000725N. J.J. also acknowledges support from the Fonds de la Recherche Scientifique (F.R.S.-FNRS). H.N., T.W., and C.V.D.B.~acknowledge the support of NWO through the grant number OCENW.XL21.XL21.038. T.C.K.N.~acknowledges support by the research programme of the Netherlands Organisation for Scientific Research (NWO).
F.G.~acknowledges funding from the European Union's Horizon Europe research and innovation programme under the Marie Sk{\l}odowska-Curie Grant Agreement Nos.~101151301 and 101270420. J.A.~is supported by a fellowship from the Kavli Foundation. M.P. is supported by the UK Research and Innovation (UKRI) grant UKRI4517.
S.H.W.L.~acknowledges support by grants from the Research Grants Council of Hong Kong (Project No.~CUHK 14304622 and 14307923). 
This work used the Dutch national e-infrastructure with the support of the SURF Cooperative using grant no.~EINF-14622, EINF-15686, EINF-18499, and EINF-19565. We also acknowledge the use of the computing infrastructure of Nikhef, which is co-supported by the NWO. We acknowledge the use of computing facilities supported by grants from the Croucher Innovation Award from the Croucher Foundation Hong Kong. Resources and services used in this work were provided by the VSC (Flemish Supercomputer Center), funded by the Research Foundation - Flanders (FWO) and the Flemish Government. Computational resources have been provided by the supercomputing facilities of the Université catholique de Louvain (CISM/UCL) and the Consortium des Équipements de Calcul Intensif en Fédération Wallonie Bruxelles (CÉCI) funded by the Fond de la Recherche Scientifique de Belgique (F.R.S.-FNRS) under convention 2.5020.11 and by the Walloon Region. This research has made use of data or software obtained from the Gravitational Wave Open Science Center (gwosc.org), a service of the LIGO Scientific Collaboration, the Virgo Collaboration, and KAGRA. This material is based upon work supported by NSF's LIGO Laboratory which is a major facility fully funded by the National Science Foundation, as well as the Science and Technology Facilities Council (STFC) of the United Kingdom, the Max-Planck-Society (MPS), and the State of Niedersachsen/Germany for support of the construction of Advanced LIGO and construction and operation of the GEO600 detector. Additional support for Advanced LIGO was provided by the Australian Research Council. Virgo is funded, through the European Gravitational Observatory (EGO), by the French Centre National de Recherche Scientifique (CNRS), the Italian Istituto Nazionale di Fisica Nucleare (INFN), and the Dutch Nikhef, with contributions by institutions from Belgium, Germany, Greece, Hungary, Ireland, Japan, Monaco, Poland, Portugal, and Spain. KAGRA is supported by Ministry of Education, Culture, Sports, Science and Technology (MEXT), Japan Society for the Promotion of Science (JSPS) in Japan; National Research Foundation (NRF) and Ministry of Science and ICT (MSIT) in Korea; Academia Sinica (AS) and National Science and Technology Council (NSTC) in Taiwan.

\section*{Data Availability Statement}

All code used to generate the data and figures in this paper is available in this GitHub repository: \texttt{\url{https://github.com/robkamcha/ripple-v2-analysis}}. The data used in this paper is available on the following Zenodo release: \texttt{\url{https://doi.org/10.5281/zenodo.25345474}}. 

\section*{AI Use Disclosure}

GitHub Copilot and Claude Code were used in the implementation of the waveforms, development of the analysis code and in the process of preparing this manuscript. The MSA instability due to the root solver was found by Claude Code and subsequently verified by the authors. The models were the latest versions available at the time of use. All generated outputs were carefully reviewed and verified by the authors.

\newpage
\appendix

\section{Autodifferentiation vs. Finite Differencing}\label{apdx:ad}

Autodifferentiation~\cite{AD_paper} constructs, at its most basic level, a graph of the elementary functions needed to execute a specific function. It then applies the chain rule to this decomposition, where the analytical derivatives are known, to compute the derivative of the full function. This leads to derivatives that can be computed at (nearly) machine precision, for the cost of a single function evaluation.

\begin{figure}
    \centering
    \includegraphics[width=\linewidth]{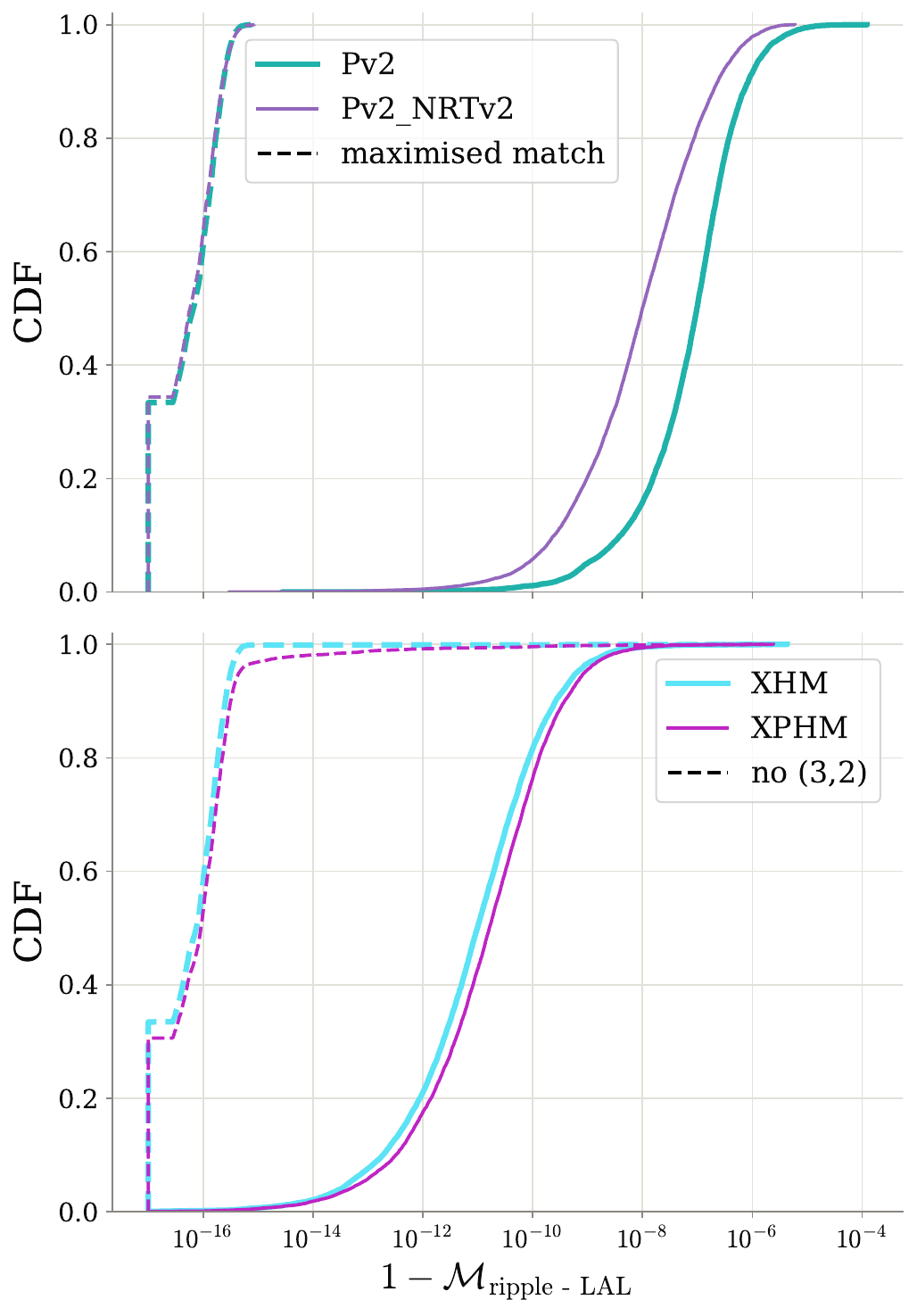}
    \caption{Impact of AD on the waveform mismatch comparisons. If left unmaximised over $t_c$, the match can become very low between \textsc{ripple} and \textsc{LAL} due to the different handling of the coalescence time in \texttt{IMRPhenomPv2}-based waveforms, as is clearly visible in the top panel. Due to the transformation between spheroidal and spherical harmonic bases in the computation of the (3,2)-mode in \texttt{IMRPhenomXHM}-based waveforms, where a second derivative is used, mismatches can become artificially inflated between \textsc{ripple} and \textsc{LAL}. Removing the (3,2)-mode from the comparison brings the mismatches near machine precision as seen in the bottom panel.}
    \label{fig:ad_fd_mm}
\end{figure}

As we are using \textsc{LAL}, which uses finite differencing methods, as the baseline for our comparison, there is a ``numerical noise floor'' we cannot hope to surpass in our testing. This can cause seemingly high mismatches in our comparison. For example, \textsc{LAL}'s \texttt{IMRPhenomPv2} and \texttt{IMRPhenomPv2\_NRTidalv2} differentiate a 10-point spline around the ringdown frequency in order to align the waveform peak at the coalescence time $t_c$, whereas \textsc{ripple} differentiates the phase directly, which leads to a timing offset in $t_c$ between the two. By maximising the match over $t_c$, we can remove this artifact. The difference between the maximised and unmaximised match is shown in the top panel of Fig.~\ref{fig:ad_fd_mm}.

Similarly, in the construction of \texttt{IMRPhenomXHM}'s (3,2)-mode the constraints put on the transformation between the spheroidal and spherical harmonics bases include a second derivative of the phase. If we leave the (3,2)-mode out of the mismatch comparison, we find near machine-precision mismatches for both waveforms as seen in the bottom panel of Fig.~\ref{fig:ad_fd_mm}.

\section{MSA Cubic Roots}\label{apdx:msa}

The observed tails in the mismatch distributions of the precessing waveforms using the MSA prescription for the computation of the Euler angles can be attributed to the prescription becoming unstable~\cite{Chatziioannou2017, kesdenEffectivePotentialsMorphological2015, gerosaPrecessionalInstabilityBinary2015} for nearly-aligned systems. While the failures described in literature concern themselves with hard failures and singularities in the prescription, we see a large loss of numerical precision in nearly-aligned spin systems without a hard failure occurring. Computing the evolution of the Euler angles requires finding the roots of a cubic equation with the following form (Eq.(21) in Ref.~\cite{Chatziioannou2017}):

\begin{align}
    \left( \frac{dS^2}{dt} \right)^2 &= -A^2 (S^6 + B S^4 + CS^2 + D) = 0\\
    &\propto  x^3 + Bx^2 +Cx + D = 0,\qquad (x = S^2)
    \label{eq:msa_cubic}
\end{align}

By shifting $x \rightarrow y - B/3$ one obtains the depressed cubic of the form $y^3+py+q_c=0$ with

\begin{equation}
  p=C-\frac{B^2}{3},\qquad q_c=\frac{2}{27}B^3-\frac{BC}{3}+D,\qquad R=\sqrt{-p/3}.
  \label{eq:depressed}
\end{equation}

The roots are given by

\begin{equation}
  x_k=2R\cos\Bigl(\theta-\frac{2\pi k}{3}\Bigr)-\frac B3,\qquad k=0,1,2 .
  \label{eq:xk}
\end{equation}

with $\theta$ computed as follows:

\begin{equation}
  a=\frac32\,\frac{q_c}{p\,R},\qquad \theta=\frac13\arccos a,
  \label{eq:trig}
\end{equation}

\begin{figure}[t]
  \centering
    \includegraphics[width=\linewidth]{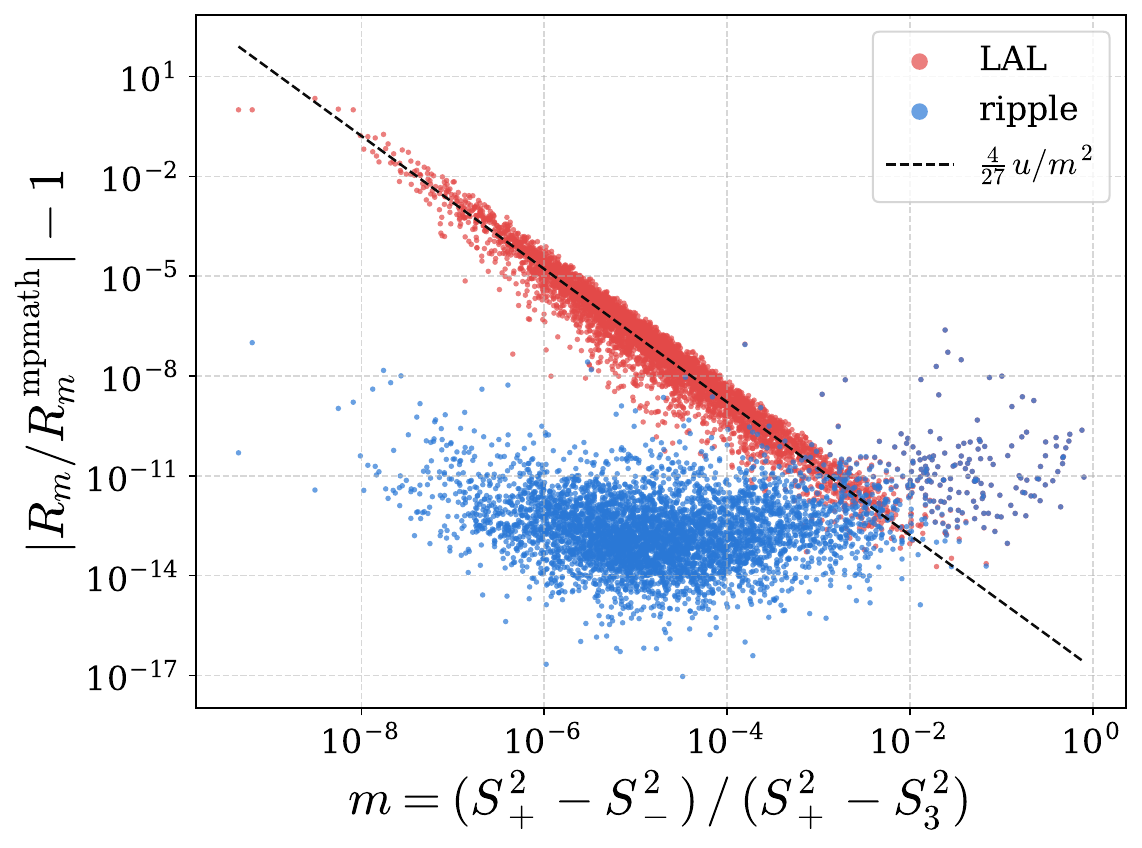}
    \caption{Relative float64 error of $R_m = S^2_+ - S^2_-$ against $m$.
    The relative error is computed with respect to \textsc{mpmath}~\cite{mpmath}
    using \textsc{LAL}'s root solver with 100-digit precision. We observe the
    expected $\frac{4}{27} u/m^2$ scaling for the \textsc{LAL} cubic solver
    whereas \textsc{ripple}'s deflated solver remains stable. The overlapping
    (purple) points at higher $m$-values form the numerical noise floor from
    the computation of other coefficients.}
    \label{fig:msa_precision}
    \centering
    \includegraphics[width=\linewidth]{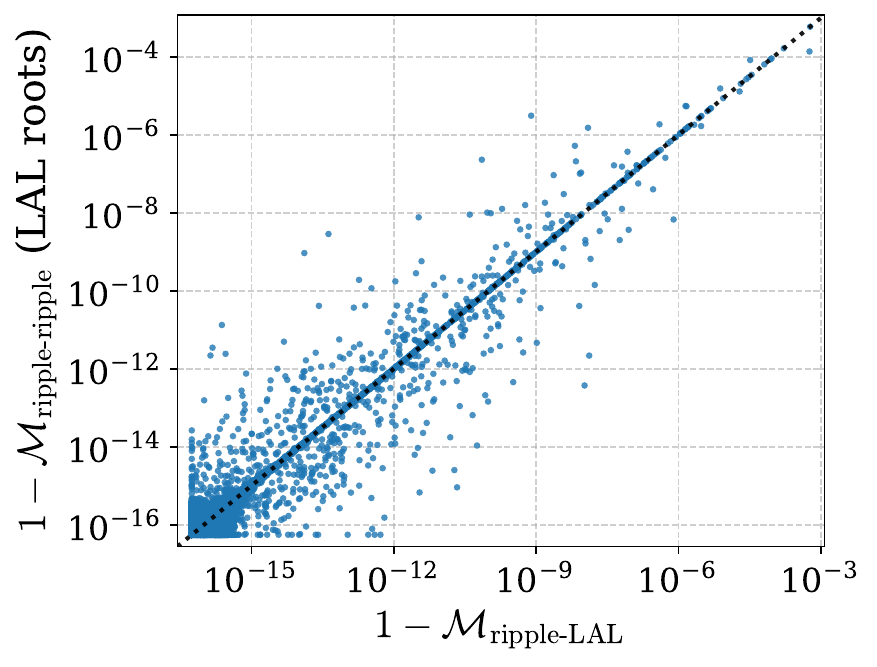}
    \caption{Mismatches between \textsc{ripple} and \textsc{ripple}, with
    \textsc{LAL}'s MSA cubic roots substituted, plotted against the
    \textsc{ripple}-\textsc{LAL} mismatches, both for
    \texttt{IMRPhenomXP\_NRTidalv3}. The close correlation indicates that numerical
    floating-point instabilities in the MSA precession computation drive the
    tail in the \textsc{ripple}-\textsc{LAL} mismatch distributions.}
    \label{fig:msa_instability}
\end{figure}

Of these roots, labelled $S^2_+, S^2_-, S^2_3$, only $S^2_+$ and $S^2_-$ are physical and correspond to the maximum and minimum turning points of $S^2$. \textsc{LAL} computes all three cubic roots using Eq.~\eqref{eq:xk}. Near alignment we have that $\theta = \pi/3 - s$ ($s \ll$) such that we can write a small deviation ($\epsilon$) from alignment $a = -1 + \epsilon$ as $\epsilon = 2 \sin^2{\frac{3s}{2}} \approx 9s^2/2$.
Taking Eq.(25) from Ref.~\cite{Chatziioannou2017}, we can write that near alignment:

\begin{align}
    m &= \frac{x_0 - x_1}{x_0 - x_2} \\
    &= \frac{\sin{s}}{\sin{\left( \frac{\pi}{3} + s \right)}}\\
    &\approx \frac{2s}{\sqrt{3}}
\end{align}

We also have that $x_0 \approx x_1 \approx R - B/3$ and $x_2 \approx -2R - B/3$. Which allows us to relate the quantities $R, R_m$ and $\epsilon$:

\begin{equation}
    \frac{R_m}{R} \propto \sqrt{\epsilon}, \quad (R_m = x_0 - x_1)
\end{equation}

In this case, $a$ is a number just above $-1$. At machine precision the spacing between floats is $u\approx2^{-53}\approx10^{-16}$ which is the minimal absolute error $a$ will carry. We can now derive:

\begin{equation}
    \frac{\delta R_m}{R_m} \simeq \frac{\delta\epsilon}{2\epsilon} \simeq \frac{u}{2\epsilon} \propto u \left( \frac{R}{R_m} \right)^2
\end{equation}

Thus for systems near alignment we can expect the $R_m$ computation to become unreliable when $R_m/R \sim \sqrt{u} \approx 10^{-8}$. These rounding errors propagate further through the MSA computation in \textsc{LAL}, which can cause erratic behaviour in the waveform generation. From the expression for $m$ we can also derive the expected scaling of the error in $R_m$ to be $\delta R_m/R_m \simeq \frac{4}{27} u/m^2$, which is the scaling observed in Fig.~\ref{fig:msa_precision}.

In \textsc{ripple}, we circumvent this instability by first deflating the polynomial by $x_2$ as near $\theta = \frac{\pi}{3}$, $x_2 = 2R\cos\left( \theta - \frac{4\pi}{3} \right) - \frac{B}{3}$ sits at a minimum of the cosine:

\begin{equation}
  \frac{\partial x_2}{\partial\theta}\Big|_{\theta=\pi/3}=-2R\sin(-\pi)=0,
\end{equation}

where errors in $\theta$ enter only at second order. Isolating this root from Eq.~\eqref{eq:msa_cubic}, we obtain:

\begin{equation}
    (x - x_2) (x^2 - \sigma x + P) = 0, 
    \label{eq:cubic_stable}
\end{equation}

with $\sigma = x_0 + x_1$ and $P = x_0x_1$. We can now use Vieta's relations for cubic roots to find the other roots without needing to evaluate the unstable $\arccos{(-1 + \epsilon)}$ for nearly-aligned systems:

\begin{equation}
    \sigma+x_2=-B, \qquad P+x_2\sigma=C, \qquad x_2P=-D.
\end{equation}

This system of equations enables us to derive two ways of computing $\sigma$ and $P$:

\begin{align}
  &\text{\textbf{direct:}}\quad \sigma=-B-x_2,\quad P=C-x_2\sigma;\qquad\qquad\\
  &\text{\textbf{deflated:}}\quad P=-\frac{D}{x_2},\quad \sigma=\frac{C-P}{x_2}.
  \label{eq:vieta}
\end{align}

For most systems $|x_2| \gg \sigma$ such that the deflated form can be used, incurring little cost in terms of precision lost due to arithmetic. In cases where $|x_2|<|{-B}-x_2|$, we use the direct form which avoids division by a small number. With these expressions, we can find the roots of the quadratic in Eq.~\ref{eq:cubic_stable}:

\begin{equation}
    S^2_{\pm} = \frac{\sigma\pm\sqrt{\max(\sigma^2-4P,\,0)}}{2},\qquad \sigma^2-4P=R_m^2
\end{equation}


In Fig.~\ref{fig:msa_precision} we see that the roots found using the method in \textsc{ripple} are stable and do not exhibit the same error scaling as \textsc{LAL}'s root finding method. To test the hypothesis that this error is driving the mismatch tails observed in \textsc{ripple}'s precessing waveforms using MSA, we use \textsc{LAL}'s root solving method in \textsc{ripple} and propagate its results through the waveform. As \texttt{IMRPhenomXP\_NRTidalv3} exhibits the largest mismatch tail in Fig.~\ref{fig:mismatches}, we regenerate the waveforms in \textsc{ripple} with the root calculation from \textsc{LAL} and calculate their mismatches against the original \textsc{ripple}-generated waveforms. Fig.~\ref{fig:msa_instability} shows that this tracks the \textsc{ripple}-\textsc{LAL} mismatches well, indicating that the root solver in the MSA prescription is driving the mismatch tails we observe in the MSA-based precessing waveforms. Because the formula is ill-conditioned for these systems, a change of one unit in the last place in a cubic coefficient can greatly affect the mismatch, so rounding differences likely explain the residual scatter in Fig.~\ref{fig:msa_instability}.

\bibliography{ripple_bib_fix}

\end{document}